\documentclass[floatfix,superscriptaddress,twocolumn,showpacs,aps,prl,amsmath,amssymb]{revtex4-2}

\usepackage{graphicx}
\usepackage{amssymb}
\usepackage{color}
\usepackage{bm}
\usepackage{multirow}

\usepackage{xcolor}

\definecolor{darkgreen}{rgb}{0,0.6,0}

\newcommand{\sub}[1]{$_{\mathrm {#1}}$}
\newcommand{\subs}[1]{$_{\mathrm {#1}}$}
\newcommand{\subm}[1]{_{\mathrm {#1}}}

\newcommand{\spsm}[1]{^{\mathrm {#1}}}

\renewcommand{\deg}{^{\circ}}
\newcommand{\Tc}{T\subm{c}}

\newcommand{\Hcc}{H\subm{c2}}

\newcommand{\Ce}{C\subm{e}}

\newcommand{\vF}{\bm{v}\subm{F}}

\newcommand{\vFn}{{v}_{\mathrm{F,node}}}

\newcommand{\vs}{\bm{v}\subm{s}}

\newcommand{\vnode}{\bm{v}\subm{F}\spsm{node}}

\newcommand{\sro}{Sr$_2$RuO$_4$}

\newcommand{\csvs}{CsV$_3$Sb$_5$}

\newcommand{\avs}{$A$V$_3$Sb$_5$}

\begin{document}

\title{Field-direction dependent quasiparticle excitations\\
originating from the gap anisotropy in the Kagome superconductor CsV$_3$Sb$_5$}

\author{Keito~Obata}
\affiliation{Department of Physics, Graduate School of Science, Kyoto University, Kyoto 606-8502, Japan}

\author{Kazumi~Fukushima}
\affiliation{Department of Physics, Graduate School of Science, Kyoto University, Kyoto 606-8502, Japan}

\author{Soichiro~Yamane}
\affiliation{Department of Physics, Graduate School of Science,  Kyoto University, Kyoto 606-8502, Japan}
\affiliation{Department of Electrical, Electronic, and Digital Science and Engineering, Graduate School of Engineering,  Kyoto University, Kyoto 615-8510, Japan}

\author{Yajian~Hu}
\affiliation{Department of Physics, Graduate School of Science,  Kyoto University, Kyoto 606-8502, Japan}

\author{Yongkai~Li}
\affiliation{Key Laboratory of Advanced Optoelectronic Quantum Architecture and Measurement, Ministry of Education (MOE), School of Physics, Beijing Institute of Technology, Beijing, 100081, P. R. China.}
\affiliation{Beijing Key Lab of Nanophotonics and Ultrafine Optoelectronic Systems, Beijing Institute of Technology, Beijing, 100081, P. R. China.}
\affiliation{Material Science Center,  Yangtze Delta Region Academy, Beijing Institute of Technology, Jiaxing, 314011, P. R. China.}

\author{Yugui~Yao}
\affiliation{Key Laboratory of Advanced Optoelectronic Quantum Architecture and Measurement, Ministry of Education (MOE), School of Physics, Beijing Institute of Technology, Beijing, 100081, P. R. China.}
\affiliation{Beijing Key Lab of Nanophotonics and Ultrafine Optoelectronic Systems, Beijing Institute of Technology, Beijing, 100081, P. R. China.}

\author{Zhiwei Wang}\email{zhiweiwang@bit.edu.cn}
\affiliation{Key Laboratory of Advanced Optoelectronic Quantum Architecture and Measurement, Ministry of Education (MOE), School of Physics, Beijing Institute of Technology, Beijing, 100081, P. R. China.}
\affiliation{Beijing Key Lab of Nanophotonics and Ultrafine Optoelectronic Systems, Beijing Institute of Technology, Beijing, 100081, P. R. China.}
\affiliation{Material Science Center,  Yangtze Delta Region Academy, Beijing Institute of Technology, Jiaxing, 314011, P. R. China.}

\author{Yoshiteru~Maeno}
\affiliation{Department of Physics, Graduate School of Science,  Kyoto University, Kyoto 606-8502, Japan}
\affiliation{Toyota Riken-Kyoto University Research Center (TRiKUC), Kyoto University, Kyoto, 606-8501, Japan}
\affiliation{Graduate School of Engineering, Kyoto University of Advanced Science (KUAS), Kyoto, 615-8577, Japan}

\author{Shingo~Yonezawa}\email{yonezawa.shingo.3m@kyoto-u.ac.jp}
\affiliation{Department of Physics, Graduate School of Science,  Kyoto University, Kyoto 606-8502, Japan}
\affiliation{Department of Electrical, Electronic, and Digital Science and Engineering, Graduate School of Engineering,  Kyoto University, Kyoto 615-8510, Japan}


\begin{abstract}
Bulk-sensitive thermodynamic investigation of superconducting (SC) gap anisotropies via detection of magnetic-field-induced quasiparticles is of fundamental importance, providing gap-structure information free from extrinsic origins such as surface contribution or impurity effects. 
Here, superconducting gap anisotropy of the Kagome material \csvs\ has been investigated based on magnetic-field-angle-resolved calorimetry performed under accurate two-axis field direction control.
We succeeded in observing six-fold oscillation in the in-plane field-angle dependence of the specific heat in the superconducting state.
Detailed investigations of the field and temperature dependences of the oscillation amplitude and sign reveal that this oscillation originates from node-like gap anisotropy.
This marks the first observation of the specific-heat oscillation due to nodal quasiparticles of hexagonal superconductors.
These results indicate highly anisotropic bulk SC gap, at least, on the vanadium electron bands with heavy effective mass.
The gap anisotropy provides strong constraints on recent active debates on the mechanism of the highly unconventional superconductivity in \csvs.
\end{abstract}

\maketitle



Superconductivity occurs as a consequence of Cooper-pair formation accompanied by opening of superconducting (SC) gap on the Fermi surface. 
For almost all superconductors, this gap is isotropic in the reciprocal space.
However, a few superconductors exhibit substantial variations in the amplitude and phase of the wavenumber-dependent gap function $\Delta (\bm{k})$.
Well-known examples are $d$-wave gaps in cuprates~\cite{Tsuei2000.RevModPhys.72.969} and heavy-fermion compounds~\cite{Izawa2001.PhysRevLett.87.057002,An2010.PhysRevLett.104.037002}, and $s_\pm$ gaps in iron-based superconductors~\cite{Ishida2009.JPhysSocJpn.78.062001}.
Such anisotropic gaps are believed to be closely linked to novel pair-formation mechanisms originating from electron correlations.
Thus, investigation on gap anisotropy is crucially important in fundamental research of superconductivity.


There are several experimental techniques that can probe SC gap anisotropies.
Although high-resolution angle-resolved photoemission spectroscopy (ARPES) can nowadays directly visualize the gap amplitude $|\Delta(\bm{k})|$ with resolutions of sub-meV~\cite{Zhang2018.Science.360.182,Zhong2023.Nature.617.488,Mine2025.CommunPhys.6.276}, surface sensitivity of this technique as well as its temperature limitation merits comprehensive bulk-sensitive low-energy probes.
One of powerful bulk-sensitive probe of $|\Delta(\bm{k})|$ is the low-temperature magnetic-field-direction dependent specific-heat measurement~\cite{Sakakibara2007.JPhysSocJpn.76.051004.review,Sakakibara2016.RepProgPhys.79.094002}.
This method utilize the fact that the number of field-induced quasiparticles depends on the relative angle between magnetic field and the Fermi velocities at nodal positions~\cite{Volovik1993.JETPLett.58.469,Vekhter1999,Vekhter2001.PhysRevB.64.064513}.
Such field-direction dependent quasiparticles lead to oscillation in the specific heat as a function of field angle.
By analyzing such oscillations, nodal position in the $k$ space can be obtained in bulk thermodynamic manner.
This method has been widely utilized to investigate existence or absence of nodal structures in various unconventional superconductors including CeCoIn\subs{5}~\cite{Izawa2001.PhysRevLett.87.057002,An2010.PhysRevLett.104.037002}, \sro~\cite{Deguchi2004.PhysRevLett.92.047002,Kittaka2018.JPhysSocJpn.87.093703} CeCu\subs{2}Si\subs{2}~\cite{Kittaka2014.PhysRevLett.112.067002}, FeSe~\cite{Sun2017.PhysRevB.96.220505}, and organic superconductors~\cite{Yonezawa2012.PhysRevB.85.140502R,Imajo2016.JPhysSocJpn.85.043705,Imajo2021.PhysRevB.103.L060508}; and sometimes lead to discoveries of novel SC states such as  nematic superconductivity~\cite{Yonezawa2017.NaturePhys.13.123}.
Nevertheless, to the best of our knowledge, field-direction dependent quasiparticle oscillation has not been reported yet in hexagonal superconductors~\cite{Sakakibara2007.JPhysSocJpn.76.051004.review,Sakakibara2016.RepProgPhys.79.094002}, which are predicted to host various interesting SC states, such as multi-component $p$, $d$, or $f$-wave states or line-nodal $f$ or $g$ wave states.
This high variety is owing to the degeneracy in the basis function sets $(x, y)$ or $(x^2-y^2, 2xy)$ under 60$^\circ$ rotation.
Thus, experimental demonstration of nodal gap detection in hexagonal superconductors is a missing piece after the pioneering theoretical predictions~\cite{Volovik1993.JETPLett.58.469,Vekhter1999,Vekhter2001.PhysRevB.64.064513} roughly three decades ago.

 
In this paper, we report node-like quasiparticle excitation in the Kagome superconductor \csvs\ observed by calorimetry under accurate two-axis field-direction control. 
We detected clear six-fold specific-heat oscillation as a function of in-plane field angle measured deep inside the SC state.
Careful investigation of this oscillation reveals that the sign of oscillation changes depending on field or temperature conditions.
Our observation provides bulk and thermodynamic evidence for the existence of low-energy quasiparticle excitations in this compound, likely to be attributed to vertical line-node-like structure.


The Kagome superconductors $A$V\subs{3}Sb\subs{5} ($A = $Cs, K, Rb) have been attracting tremendous attention in recent years as ideal materials to explore physics originating from the Kagome lattice~\cite{Ortiz2019.PhysRevMaterials.3.094407,Ortiz2020.PhysRevLett.125.247002,Neupert2022.NaturePhys.18.137,Jiang2022.NatlSciRev.10.nwac199}.
This family of compounds at room temperature contains undistorted Kagome lattice formed by vanadium atoms, crystallizing in a hexagonal space group $P6/mmm$.
Their electronic band structures contain features expected for a two-dimensional Kagome network, such as flat band, Dirac points, and van-Hove singularities (vHs)~\cite{Gu2022.PhysRevB.105.L100502}.
Importantly, the Fermi level lies close to one of the vHs.
Indeed, the charge-density-wave (CDW) order occurring at around 80-100~K is now believed to originate from bond-order fluctuations stemming from nestings among the vHs~\cite{Tan2021.PhysRevLett.127.046401,Tazai2022.SciAdv.8.eabl4108,Tazai2023.NatureCommun.14.7845}.
The origin and nature of the SC state ($\Tc \sim 3$~K for $A = $Cs) are also extensively investigated but the debate has not been settled yet.
Even among studies on the pristine \csvs\ under ambient pressure, some experiments have revealed ordinary $s$-wave like features~\cite{Mu2021.ChinPhysLett.38.077402,Shibata2025.CommunPhys.8.298} whereas others reveal node-like or nighly-anisotropic  behavior~\cite{Zhao2021.arxiv.2102.08356,Roppongi2023.NatureCommun.14.667,Feng2025.NatureCommun.16.3643,Mine2025.CommunPhys.6.276,Hossain2025.NaturePhys.21.556}.
Breaking of the time-reversal symmetry is indicated by observation of SC diode effects or spontaneous thermal Hall effects~\cite{Le2024.Nature.630.64,Yoshida2025.SciAdv.11.eadu2973}, indicative of multi-component superconductivity, which has been theoretically proposed~\cite{Wu2021.PhysRevLett.127.177001,Tazai2022.SciAdv.8.eabl4108,Tazai2026.NatureCommun.17.9114}.
Multi-component superconductivity is also revealed by the in-plane $\Hcc$ anisotropy in \csvs~\cite{Fukushima2024.NatureCommun.15.2888}.
Here, to provide thermodynamic bulk evidence on the gap structure, we report experiments on field-direction-resolved quasiparticle excitation.


In this work, we used a single crystalline sample of \csvs\ prepared by self-flux method.
Among the prepared crystals, we choose a high-quality crystal exhibiting clear Laue spots and sharp CDW and SC transitions.
Specific heat was measured using a hand-made calorimeter utilizing the AC method~\cite{Sullivan1968,Velichkov1992.Cryogenics.32.285}.
The strength and direction of the magnetic field were controlled by using the vector magnet system~\cite{Deguchi2004RSI}.
The direction of the crystalline principle axes were calibrated based on the out-of-plane and in-plane anisotropies of $\Hcc$, together with Laue photographs.
The accuracy of the field alignment with respect to the $ab$ plane is better than $0.1^\circ$, by making use of large out-of-plane $\Hcc$ anisotropy of around 10.
Because of much smaller in-plane anisotropy, the in-plane accuracy is around 2-3 degrees.
Details of the experimental procedure is described in Ref.~\cite{Fukushima2024.NatureCommun.15.2888}.


First we show in Fig.~\ref{fig:c-T_c-H} the temperature dependence of the electronic specific heat $\Ce$ of \csvs\ divided by temperature $T$. 
In the normal state, $\Ce/T$ is temperature independent as expected for metals.
On cooling across $\Tc$, $\Ce/T$ exhibits sharp jump due to the SC transition.
The height of the jump amounts $\Delta \Ce/\gamma\subm{e}T \sim 1.0$, which is noticeably smaller than the prediction of the Bardeen-Cooper-Schrieffer (BCS) theory, namely $\Delta \Ce/\gamma\subm{e}T \sim 1.43$.
In the SC state, $\Ce/T$ exhibits linear-like temperature dependence, in clear contrast to the exponential behavior expected from the BCS theory shown with the black curve.
These deviation from the BCS prediction can be described if the SC gap has substantial anisotropy.
Indeed, the $\Ce/T$-T curve is well fitted with the theoretical curve for line-nodal gap structure~\cite{HasselbachK1993.PhysRevB.47.509}, as shown with the red curve in Fig.~\ref{fig:c-T_c-H}.




\begin{figure}[t]
\begin{center}
\includegraphics[width=0.9\linewidth]{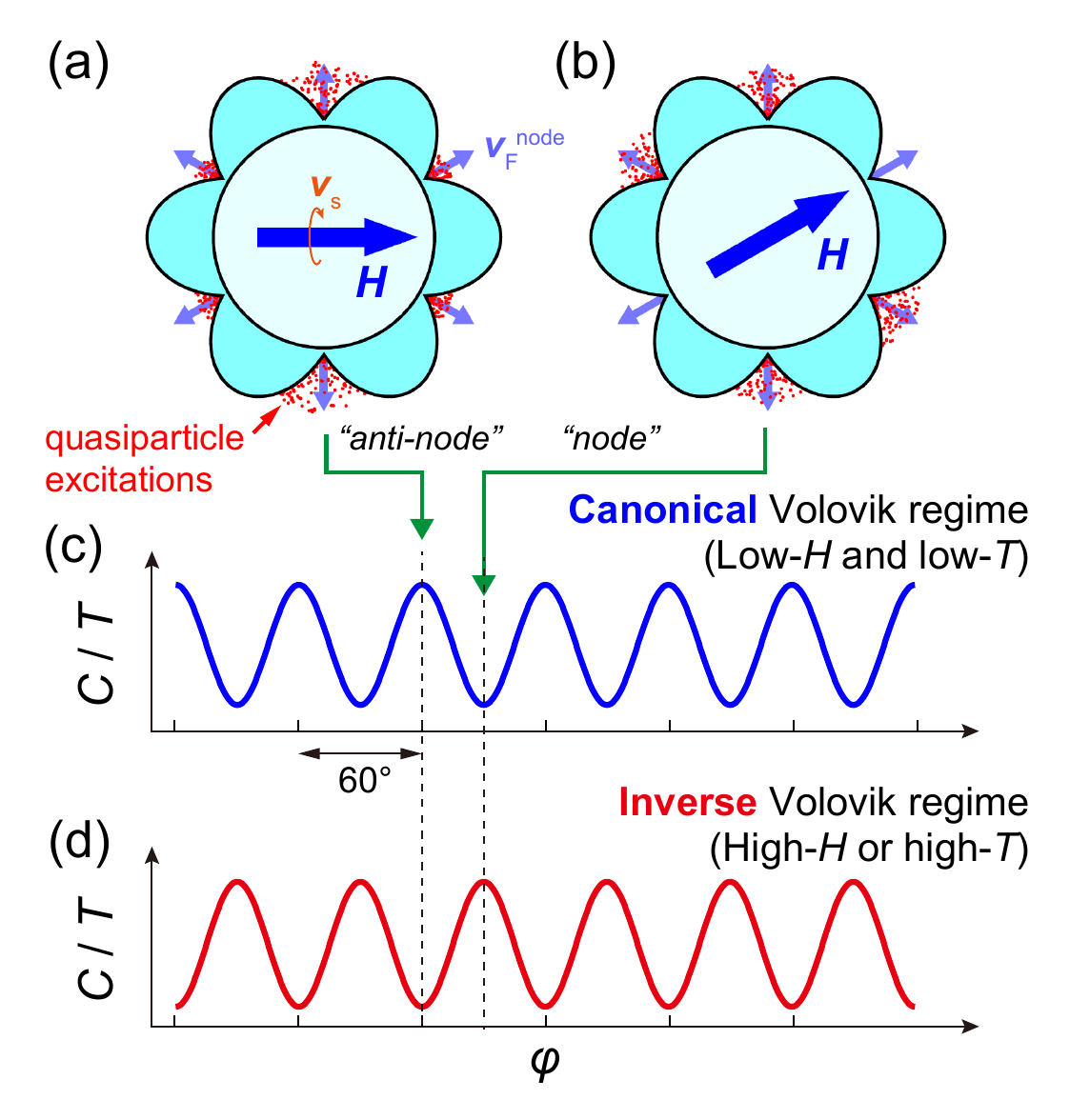}
\end{center}
\caption{
Schematic of specific-heat oscillation due to node-like gap in a hexagonal superconductor.
The circles in (a) and (b) illustrate the Fermi surface and the width of the light blue regions indicate the SC gap amplitude on that Fermi surface.
The light purple arrows show directions of Fermi velocities at nodal points, $\vnode$.
(a) When the magnetic field $\bm{H}$ is along the anti-node direction, the quasiparticle excitation (red dots) occurs in all six node-like structure. 
(b) When the field is along one of the nodal direction, the excitation at nodes whose $\vnode$ is parallel to $\bm{H}$ is zero. 
(c) If the temperature and field are sufficiently low, denoted as the Volovik regime, specific heat is expected to be larger for the anti-node direction (a) than the nodal direction (b), resulting in six-fold oscillation as a function of in-plane field angle $\phi$.
(d) In the inverse Volovik regime with higher temperature or fields, the sign of the specific-heat oscillation becomes opposite. 
\label{fig:Oscill_schematic}
}
\end{figure}

Next, we focus on the main result of this Letter, namely the in-plane field-angle dependent specific heat.
In type-II superconductors under magnetic field above the lower critical field $H\subm{c1}$, quantized vortices penetrate the superconductor and supercurrent flows around the vortices.
If the SC gap has nodal portions, this supercurrent excite delocalized quasiparticles around the nodes. 
This is called the Volovik effect.
One primary consequence of the Volovik effect is the $\sqrt{H}$ behavior in the field-strength dependence of the specific heat~\cite{Volovik1993.JETPLett.58.469}, which is discussed in Supplemental Material.
Another more definitive consequence is that the quasiparticle excitation around a node depends on the relative angle between magnetic field and the Fermi velocity at the node $\vnode$~\cite{Vekhter1999,Vekhter2001.PhysRevB.64.064513}.
In particular, if temperature and field are sufficiently low, denoted here as the Volovik regime, the excitation at a node should be weak when the field and $\vnode$ is parallel as shown in Fig.~\ref{fig:Oscill_schematic}.
Thus, specific heat is slightly larger in fields parallel to the anti-node direction (Fig.~\ref{fig:Oscill_schematic}(a)) than in fields parallel to the nodal direction (Fig.~\ref{fig:Oscill_schematic}(b)).
Thus, the specific heat should oscillate as a function of the in-plane field angle as illustrated in Fig.~\ref{fig:Oscill_schematic}(c).
Detailed discussion is given in Supplemental Material, 
However, outside the Volovik regime, there is an inverse Volovik regime, where the oscillation exhibits sign change due to additional quasiparticle excitations~\cite{VorontsovA2006.PhysRevLett.96.237001,Vorontsov2007.PhysRevB.75.224501,An2010.PhysRevLett.104.037002}.
In some cases, another sign changes might occur with further increase of temperature or field~\cite{Vorontsov2007.PhysRevB.75.224501}. 
Therefore, detailed examination of the oscillation under various conditions is necessary to conclude the gap anisotropy.

\begin{figure}[t]
\begin{center}
\includegraphics[width=\linewidth]{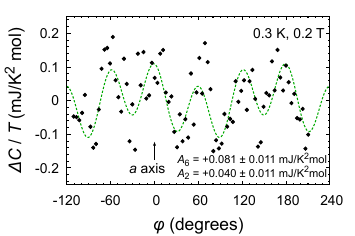}
\end{center}
\caption{
Oscillatory component of the specific heat of \csvs\ as a function of the in-plane field angle $\phi$ measured at 0.3~K and 0.2~T. 
Here, $\phi$ is measured from the crystalline $a$ axis.
The green broken curve show the result of fitting with two- and six-fold sinusoidal function. 
The obtained oscillation amplitudes are given in the graph.
\label{fig:Oscill_single}
}
\end{figure}

\begin{figure*}[t]
\begin{center}
\includegraphics[width=0.95\linewidth]{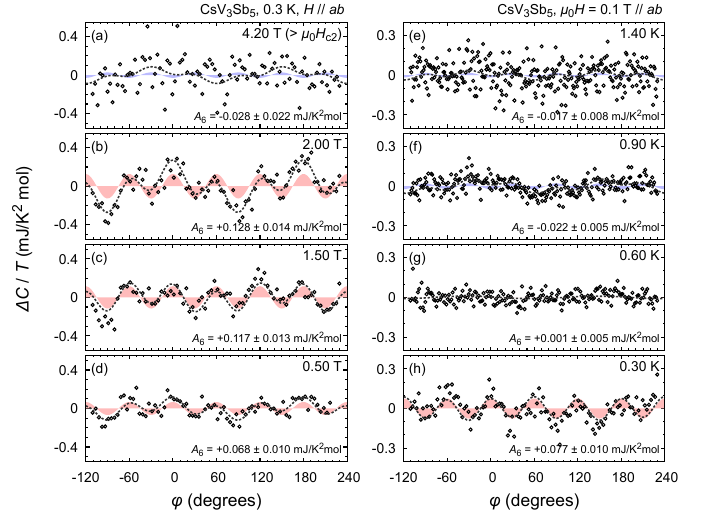}
\end{center}
\caption{
In-plane field-angle dependent specific heat of \csvs\ originating from its gap anisotropy.
(a)-(d) Field-angle oscillatory part of the specific heat, $\Delta C/T$, measured at 0.3~K under various magnetic fields.
(e)-(h) $\Delta C/T$ measured at 0.1~T at various temperatures. 
In each panel, the black circles are experimental data whereas the black broken curve shows results of the fitting $\Delta C/T(\phi) = A_6\cos(6\phi) + A_2\cos(2\phi) + B_2\sin(2\phi)$ to the data.
The color-shaded regions illustrates the obtained six-fold oscillatory component $A_6\cos(6\phi)$, with their colors indicating the sign of $A_6$
(red and blue colors indicate positive and negative values of $A_6$, respectively).
The actual value of $A_6$, together with its asymptotic error, is shown in each panel.
\label{fig:c-phi}
}
\end{figure*}

In Fig.~\ref{fig:Oscill_single}, we plot field-angle dependent specific heat measured deep inside the SC phase.
We observed clear six-fold oscillation together with a minor two-fold component, as presented by the green broken curve.
If the SC gap were isotropic, such oscillation would not observed in such a low-field and low-temperature condition. 
Also, an oscillation originate merely from in-plane $\Hcc$ anisotropy cannot explain the observed behavior, as discussed in detail in Supplemental Material.
Therefore, this oscillation is direct thermodynamic evidence for a highly anisotropic gap in \csvs.
In Fig.~\ref{fig:c-phi}, we plot similar datasets taken at various field and temperature conditions.
At low temperature and low field, the data is well fitted with a combination of six and two-fold sinusoidal functions as shown with the broken curves.
The two-fold component might be related to the nematicity in the CDW or in the SC states~\cite{Xiang2021.NatureCommun.12.6727,Nie2022.Nature.604.59,Xu2022.NaturePhys.12.1470,Fukushima2024.NatureCommun.15.2888}.
Since this two-fold component is found to be small and to exhibit complicated temperature and field dependences, we in this Letter focus on the six-fold component, which is free from complications such as pinning of SC nematicity.

\begin{figure}[t]
\begin{center}
\includegraphics[width=\linewidth]{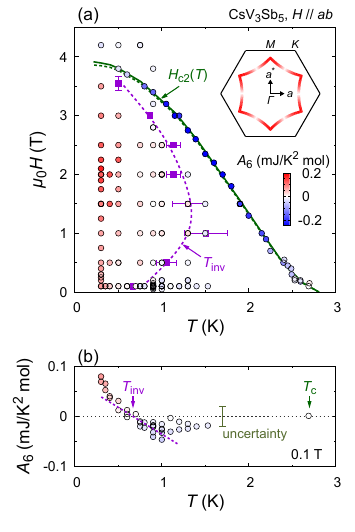}
\end{center}
\caption{
Temperature and field dependence of the six-fold specific-heat oscillation amplitude $A_6$ in \csvs.
(a) Color map of $A_6$ in the $H$-$T$ SC phase diagram.
The color of a circle indicates the $A_6$ value measured at the condition shown by the position of the circle.
The green solid and broken curves respectively indicate $\Hcc$ for $H\parallel a$ and $H\parallel a^\ast$, respectively.
The purple squares show $T\subm{inv}$ or $H\subm{inv}$ obtained from $T$ or $H$ dependence of $A_6$, as exemplified in (b).
The purple broken curve is a guide to the eyes.
The inset is a schematic of the gap anisotropy on the $\beta$ Fermi surface reported by ARPES~\cite{Mine2025.CommunPhys.6.276}, with the gap amplitude illustrated by the strength of red color. 
The solid line represents the two-dimensional Brillouin zone.
To be consistent with this anisotropy, the phase diagram portion with positive $A_6$ should be in the inverse Volovic regime.
(b) Temperature dependence of $A_6$ measured at 0.1 T. 
There is a sign change at $T\subm{inv}\sim 0.67$~K, which was obtained by linear fitting described by the broken line.
The experimental uncertainty ($\sim \pm 0.02 $~mJ/K$^2$mol) estimated by the variations in $A_6$ measured in the same conditions is shown by the green line.
\label{fig:C6_colorplot}
}
\end{figure}

The extracted six-fold oscillatory component is shown with the shaded background in Fig.~\ref{fig:c-phi} and the color of the shade indicate the sign of the six-fold oscillation amplitude $A_6$ (red for positive $A_6 > 0$ and blue for $A_6 < 0$).
The value of $A_6$ with its uncertainty is also shown inside each panel.
At 0.3~K, when the field is lower than $\Hcc$, $\Ce/T$ exhibits clear six-fold oscillation with positive $A_6$, as shown in the panels (b)-(d).
We comment that, in the normal state above $\Hcc$ (panel (a)), the obtained $A_6$ is nearly equal to the error bar, and thus the six-fold oscillation is concluded to be an intrinsic SC property.
Next, we focus on the temperature dependence of the oscillation measured at 0.1~T (panels (e)-(f)).
The oscillation has a positive $A_6$ at 0.3~K, then diminishes at 0.6~K, and then changes to a negative $A_6$ above 0.9~K.
Notice that, although the oscillation in the raw data above 0.9~K is comparable to the noise level, the fitting analysis yields $A_6$ values much larger than the asymptotic standard errors of the fit.
Moreover, this trend that $A_6$ goes to negative with increasing temperature is well reproducible, as summarized in Fig.~\ref{fig:C6_colorplot}(b).
Such sign reversal of $A_6$ is also observed at higher magnetic fields.
Thus, we conclude that the six-fold specific-heat oscillation in \csvs\ exhibits a sign change between high-$T$ and low-$T$ regions, as presented in Fig.~\ref{fig:C6_colorplot}(a).


The sign change in the oscillation is quite important.
Theories and experiments on tetragonal $d$-wave superconductors have revealed that such sign changes should occur if the oscillation originates from node-like structures running perpendicularly to the field-rotation plane~\cite{VorontsovA2006.PhysRevLett.96.237001,An2010.PhysRevLett.104.037002,Sun2017.PhysRevB.96.220505}.
In contrast, if the oscillation originates from node-like structures in the field-rotation plane but accompanied by substantial Fermi-velocity anisotropy, such sign changes do not occur~\cite{Kittaka2018.JPhysSocJpn.87.093703}.
Thus, the observation of the oscillation sign change provide strong evidence that the node-like structures in \csvs\ runs perpendicularly to the $k_x$-$k_y$ plane.


In this work, we have revealed field-direction dependent low-energy quasiparticle excitation in \csvs, providing thermodynamic evidence for node-like highly anisotropic gap structure.
Although such six-fold quasiparticle oscillation has been tested in hexagonal superconductors such as UPt\sub{3}~\cite{Kittaka2013.JPhysSocJpn.82.024707} or UPd\sub{2}Al\sub{3}~\cite{Shimizu2016.PhysRevLett.117.037001}, it has never been identified to the best of our knowledge.
Thus our observation marks its first clear observation.

As illustrated in Fig.~\ref{fig:Oscill_schematic}, at low-temperature and low-field region, $\Ce(\phi)/T$ should exhibit minima for fields along the nodal direction and maxima along the anti-nodal direction.
Thus, a naive interpretation of our low-temperature data, namely $\Ce(\phi=0\deg)/T > \Ce(\phi=30\deg)/T$, is that node-like structures are located along $\phi=30\deg$ direction, namely the $a^\ast$ direction~\footnote{One should be careful that $a$ and $a^\ast$ directions are not equivalent in hexagonal systems: they are angled by $30^\circ$ or $90^\circ$.}
Nevertheless, we have another possibility;
if the phase diagram portion with positive $A_6$ is still outside the canonical Volovik regime, there should be additional sign change in $A_6$ at a lower-temperature region~\cite{VorontsovA2006.PhysRevLett.96.237001}.
In this case, the SC gap should have node along the $a$ direction.
This second possibility is more likely since this is consistent with the recent ARPES study~\cite{Mine2025.CommunPhys.6.276}, which reported highly anisotropic gap with minima along the $\Gamma$-$K$ line ($a$ direction) on the $\beta$ Fermi surface at 2~K (inset of Fig.~\ref{fig:C6_colorplot}(a)).
This anisotropy is also consistent with various theories on the anisotropic $s$-wave, or $p$ wave, chiral-$d$ wave, $f$-wave states~\cite{Wu2021.PhysRevLett.127.177001,Tazai2022.SciAdv.8.eabl4108,Ding2022.PhysRevB.105.174518}.
Moreover, many theories predict that the oscillation amplitude should exhibit sign change as a function of magnetic field, if the temperature is low enough~\cite{Vorontsov2007.PhysRevB.75.224501,An2010.PhysRevLett.104.037002,Sun2017.PhysRevB.96.220505}.
In our case, at 0.3~K, the $H$ dependence of $A_6$ has no sign change as shown in Fig.~\ref{fig:A6-H}, which supports the scenario that 0.3~K is still in the inverse Volovik regime.


As mentioned in the introduction, there are several experiments that support $s$-wave-like SC states in \avs,
whereas anisotropic gap with node-like structure other experiments. 
We can notice that probes that are more sensitive to the Sb band or bands with lighter effective mass tends to show $s$-wave-like behavior~\cite{Mu2021.ChinPhysLett.38.077402,Shibata2025.CommunPhys.8.298}, whereas probes that are more sensitive to heavier bands tends to show node-like behavior~\cite{Zhao2021.arxiv.2102.08356,Mine2025.CommunPhys.6.276,Hossain2025.NaturePhys.21.556}.
Our specific heat is of course sensitive to bands with heavy effective masses.
These facts imply that the SC nature in \csvs\ is highly band-selective and heavy V bands is responsible for the unconventional behavior. 
Indeed, recent APRES study showed that gap anisotropy is significant only in the $\beta$ band originating from V, whereas Sb-based $\alpha$ band have isotropic SC gap~\cite{Mine2025.CommunPhys.6.276}.
This supports that the vHs on the V bands are primary origins of the unconventional superconductivity in \csvs.

In our previous publication, six-fold $\Hcc$ anisotropy that is robust against temperature was observed~\cite{Fukushima2024.NatureCommun.15.2888}. 
The six fold $\Hcc$ anisotropy has been discussed in the context of UPt\sub{3} and it has been concluded that two-component SC order parameters are required to explain the anisotropy~\cite{Agterberg1995.PhysRevB.51.8481,Sauls1996.PhysRevB.53.8543,Krotkov2002.PhysRevB.65.224506,Venderbos2016.PhysRevB.94.094522}.
Thus, it is likely that \csvs\ has a two-component order parameter, such as chiral-$d$-wave. 
Indeed, chiral-$d$-wave superconductivity in \csvs\ has been theoretically proposed~\cite{Wu2021.PhysRevLett.127.177001,Tazai2026.NatureCommun.17.9114,Schultz2026.NatureCommun.17.4557}, and here are several experiments hinting for chiral superconductivity~\cite{Le2024.Nature.630.64,Yoshida2025.SciAdv.11.eadu2973}.
However, putatively, SC gaps of chiral-$d$-wave states should be fully-gapped, incompatible with the vertical line-node-like structures revealed in the present study.
Thus, the node-like structure is probably ``accidental'', without any protection by the pairing symmetry.

In summary, we have performed field-angle-resolved calorimetry in \csvs\ with very precise field-direction control.
The observed six-fold specific-heat oscillation under in-plane field rotation accompanied by sign reversal indicate highly anisotropic SC gap with vertical near-node-like structure, at least on V bands with heavy effective masses.
Comparing with the ARPES experiment and theories, the observed quasiparticle oscillation is likely to be dominated by scatterings outside the canonical Volovik regime.
The intrinsic node-like structure provides strong constraints on the mechanism of the highly unconventional superconductivity intertwined with interesting band topology and intertwined charge orders.


\bibliographystyle{./apsrev4-1_nocomma_misc-modified_with-title.bst}

\bibliography{%
CuxBi2Se3_v2.bib,%
Sr2RuO4.bib,%
heavy-Fermion.bib,%
SC.bib,%
measurement_technique.bib,%
high-Tc.bib,%
superconductors.bib,%
AV3Sb5.bib,%
Fe-Pn.bib,%
TMTSF.bib,%
organic_SC.bib%
}

\section*{Acknowledgments}

We acknowledge Y.~Yanase, G.~Mattoni, S.~Kitagawa, K.~Ishida, J.~W.~F.~Venderbos, D.~Agterberg, S.~D.~Wilson, K.~Okazaki for fruitful discussion.
The work at Kyoto Univ. was supported by Grant-in-Aids for 
Scientific Research on Innovative Areas ``Quantum Liquid Crystals'' (KAKENHI Grant Nos. 20H05158, 22H04473) from the Japan Society for the Promotion of Science (JSPS),
Grant-in-Aids for Academic Transformation Area Research (A) ``1000 Tesla Science'' (KAKENHI Grant No. 23H04861) from JSPS,
Grant-in-Aids for Academic Transformation Area Research (A) ``Quantum Asymmetry'' (KAKENHI Grant Nos. 24H01663 and 26H00656) from JSPS,
a Grant-in-Aid for JSPS Fellows (KAKENHI Grant No. 20F20020) from JSPS,
Grant-in-Aids for Scientific Research (KAKENHI Grant Nos. 17H06136, 22H01168, and 24H00194) from JSPS,
by Core-to-Core Program (No. JPJSCCA20170002) from JSPS,
by a research support funding from The Kyoto University Foundation, 
by ISHIZUE 2020 and 2023 of Kyoto University Research Development Program, 
and by The Murata Science and Education Foundation.
S.~Yonezawa acknowledges support for the construction of the calorimeter from Research Equipment Development Support Room of the Graduate School of Science, Kyoto University; and support for liquid helium supply from Low Temperature and Materials Sciences Division, Agency for Health, Safety and Environment, Kyoto University.
The work at Beijing Institute of Technology (BIT) was supported by National Science Foundation of China (NSFC) (Grants Nos: 92065109; 12321004, 12234003), the National Key R\&D Program of China (Grant Nos. 2020YFA0308800 and 2022YFA1403400), the Beijing Natural Science Foundation (Grant No. Z210006).
Z.~Wang thanks the Analysis \& Testing Center at BIT for assistance in facility support.

\clearpage

\renewcommand{\thepage}{S\arabic{page}}
\setcounter{page}{1}

\setcounter{figure}{0}
\renewcommand{\thefigure}{S\arabic{figure}}

\setcounter{table}{0}
\renewcommand{\thetable}{S\arabic{table}}

\setcounter{equation}{0}
\renewcommand{\theequation}{S\arabic{equation}}

\onecolumngrid

\begin{center}
{\large \bf Supplemental Materials for\\``Field-direction dependent quasiparticle excitations\\
originating from the gap anisotropy in the Kagome superconductor CsV$_3$Sb$_5$''}
\end{center}


\section*{Supplementary Methods}


High-quality single crystals of \csvs\ were grown by a self-flux method with binary Cs-Sb as flux. 
The molar ratio between Cs$_{0.4}$Sb$_{0.6}$ and CsV$_3$Sb$_5$ was chosen to be 20:1. 
The raw material was loaded in an alumina crucible.
We sealed the crucible in an evacuated quartz tube under vacuum of $2\times 10^{-4}$~Pa. 
We heated the tube to 1000$^\circ$C at a rate of 5$^\circ$C/h with a muffle furnace. 
After the temperature was kept at 1000$^\circ$C for 12~h, 
it was cooled to 200$^\circ$C at a rate of 3$^\circ$C/h. 
Subsequently, the furnace heater was switched off. 
The remaining flux was removed by distilled water to obtain shiny crystals with hexagonal shapes.

To characterize crystals, we used the Laue photographs and magnetization measurements.
Laue photographs were taken by using a commercial Laue camera (Rigaku, RASCO‐BL2), with incident X-ray along the $c$ axis. 
For samples exhibiting sharp Laue spots, we measured the DC magnetization using a commercial superconducting quantum interference device (SQUID) magnetometer (Quantum Design, MPMS-XL).
A sample was mounted in a plastic straw carefully so that we do not apply excessive strain.
We finally chose a crystal exhibiting sharp SC transition with nearly 100\% volume fraction in the following specific-heat measurements.


The specific heat was measured using a home-made low-background calorimeter~\cite{Yonezawa2017.NaturePhys.13.123, Fukushima2024.NatureCommun.15.2888}. 
The background contribution was measured using a silver plate as a reference sample and was subtracted from the data.
We used the AC method~\cite{Sullivan1968}, which has an advantage of high resolution than other methods.
Details of the calorimetry is described in Ref.~\citenum{Fukushima2024.NatureCommun.15.2888}.
We used a ${}^3$He-${}^4$He dilution refrigerator (Oxford Instruments, Kelvinox 25) to cool the sample.


The field direction control was achieved by the vector magnet system~\cite{Deguchi2004RSI}, which consists of a vertical and horizontal SC magnets (Cryomagnetics, VSC-3050) placed on a horizontal rotating stage. 
By controlling the relative strengths of the currents to the vertical and horizontal magnets, we can change the polar angle of the magnetic field. 
By rotating the stage, we can also control the azimuthal field angle.
The crystalline directions of the sample placed in the vector magnet was determined in-situ by making use of the $\Hcc$ anisotropy. 
The out-of-plane field misalignment is evaluated to be less than 0.1$^\circ$ in $\theta$ direction.
Thus, the extrinsic two-fold anisotropy originating from field misalignment is negligible in our study.
Detailed procedure of the field alignment, as well as the evaluation of the alignment accuracy, is described in Ref.~\citenum{Fukushima2024.NatureCommun.15.2888}.

\section*{Temperature dependence of the electronic specific heat}

\begin{figure}[h]
\begin{center}
\includegraphics[width=0.45\linewidth]{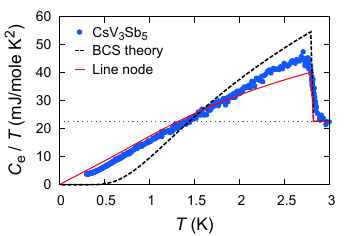}
\end{center}
\caption{
Temperature dependence of the electronic specific heat $\Ce$ of \csvs\ divided by temperature $T$ measured in $H = 0$. 
A sharp SC transition was observed with $\Tc = 2.8$~K.
The overall $T$ dependence does not follow the conventional BCS behavior (black dashed curve) whereas the data is better described by the line-nodal model (red solid curve).
\label{fig:c-T_c-H}
}
\end{figure}

\section*{Detection of gap anisotropy using field-angle-dependent specific heat}


Magnetic-field dependent quasiparticle excitation provides directional information on the gap anisotropy. 
Under magnetic field above the lower critical field $H\subm{c1}$, quantized vortices penetrate the superconductor and supercurrent with velocity $\vs$ flows around the vortices.
Such flow induce Doppler shift in the quasiparticle spectrum as $\delta E(\bm{k})\propto \vF(\bm{k})\cdot \vs$, where $\vF$ is the Fermi velocity at the wavenumber $\bm{k}$~\cite{Volovik1993.JETPLett.58.469}.
Since $\vs$ is perpendicular to vortices and thus it is well assumed to be perpendicular to the applied magnetic field, the Dopper shift $\delta E$ is also dependent on magnetic-field direction~\cite{Vekhter1999,Vekhter2001.PhysRevB.64.064513}. 
If $\Delta E(\bm{k}, \bm{H})$ exceeds the $k$-local gap $\Delta(\bm{k})$, a part of Cooper pairs are destroyed and quasiparticle are instead excited.
Such additional excitation are detectable by the specific heat. 

If one measures field-strength dependence of the electronic specific heat $\Ce$ at a temperature much lower than $\Tc$,
and if the Fermi velocity at a gap node or zero, $\vFn$, has a component perpendicular to the magnetic field, $\Ce(H)$ exhibits $\sqrt{H}$ behavior at low $H$~\cite{Volovik1993.JETPLett.58.469}.
This is called the Volovik effect.
Moreover, $\Ce$ dominated by the Volovik effect is also dependent on field direction. 
Thus, when rotating magnetic field, $\Ce$ exhibits oscillation depending on the relative angles between $\vFn$ and $H$

Such oscillation in the Volovik regime, i.e. the region where $T$ and $H$ are both low enough,  is illustrated in Fig.~\ref{fig:Oscill_schematic}.
When the magnetic field $\bm{H}$ is along the anti-node direction (panel (a)), since none of $\vnode$ are parallel to $\bm{H}$, the quasiparticle excitation (red dots) occurs in all six node-like structure. 
If we denote the number of excitation at nodes perpendicular to the field as $N\subm{exc}$, the other four nodes should have excitations of $N\subm{exc}/2$.
This is because the excitation strength is proportional to $\vnode\cdot\vs$, where $\vs$ is the superfluid velocity around vortices.
Since $\vs$ is  perpendicular to the external field $\bm{H}$, $\vnode\cdot\vs$ should be proportional to  $\cos(\phi\subm{node}+\pi/2)$, where $\phi\subm{node}$ is the angle between $\bm{H}$ and $\vnode$. 
Thus, the total excitation strength roughly amounts $4N\subm{exc}$.
When the field is along one of the nodal direction (panel (b)), the excitation at nodes whose $\vnode$ is parallel to $\bm{H}$ is zero, whereas the other four nodes should exhibits $\sqrt{3}N\subm{exc}/2$ excitations, yielding the total excitation of $2\sqrt{3}N\subm{exc}$. 
Since $4N\subm{exc}>2\sqrt{3}N\subm{exc}$, specific heat is expected to be larger for the anti-node direction (a) than the nodal direction (b), resulting in six-fold oscillation as a function of in-plane field angle $\phi$, as illustrated with the blue curve in (c).


\section*{Field-strength dependence and Schottky-like contribution}

If the SC gap has nodal portions, the vortex-induced supercurrent excite delocalized quasiparticles. 
This is called the Volovik effect and is known to cause $\Ce/T\propto \sqrt{H}$ behavior near $H = 0$ at low temperature. 
In contrast, fully-gapped superconductors should obey the relation $\Ce/T\propto H$, since the number of quasiparticles is proportional to the number of penetrating vortices.

\begin{figure*}[t]
\begin{center}
\includegraphics[width=0.90\linewidth]{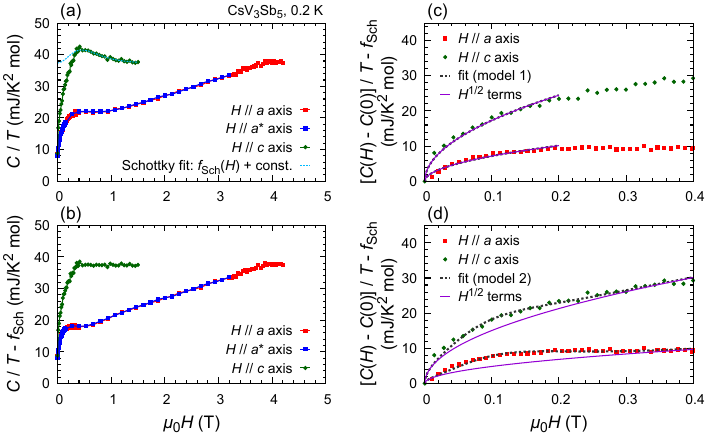}
\end{center}
\caption{
Field-strength dependence of the specific heat of \csvs.
(a) Raw data. From the field-dependent behavior above $\Hcc$ for $H\parallel c$, existence of a Schottky-like contribution is evident. 
This Schottky-like contribution is estimated by fitting $f\subm{Sch}$ to the data above $\mu_0\Hcc = 0.45$~T.
The result of the fit is shown by the dotted curve.
(b) Data after subtraction of $f\subm{Sch}$. The normal-state data for $H\parallel c$ is now flat. Nevertheless, we cannot deny possibility of additional Schottky-like contribution at lower fields. 
(c) Low-field fitting based on the model 1 (i.e. without additional Schottky-like contribution; Eq.~\eqref{eq:model1}). 
The fits were performed up to 0.2~T. 
Results of the fit (gray dotted curves) are dominated by the $\sqrt{H}$ term (purple curves). 
(d) Low-field fitting based on the model 2 (i.e. with additional Schottky-like contribution; Eq.~\eqref{eq:model2}). 
The fits were performed up to 0.4~T.
Results of the fit (gray dotted curves) are still dominated by the $\sqrt{H}$ term (purple curves). 
\label{fig:c-H}
}
\end{figure*}

As plotted in Fig.~\ref{fig:c-H}(a), our sample exhibited Schottky-like contribution in the field range between 0 and 1~T, as clearly evidenced by field-dependent behavior above $\mu_0\Hcc$ ($\sim 0.45$~T) for $H\parallel c$ (green circles). 
This contribution is very likely to be related to the Curie-like magnetic susceptibility, which is often observed in the \avs\ family ~\cite{Ortiz2019.PhysRevMaterials.3.094407,Ortiz2020.PhysRevLett.125.247002}, or to the unconventional magnetic relaxation reveled by recent nuclear magnetic resonance study~\cite{Shibata2025.CommunPhys.8.298}. 
We first estimated this contribution by fitting the standard Schottky specific-heat formula for a two-level Zeeman-split system,
\begin{align*}
f\subm{Sch}(H) = \frac{C\subm{Sch}}{T}= \frac{N(\mu\subm{eff} \mu_0 H)^2}{k\subm{B}T^3} \frac{\exp(-\mu\subm{eff} \mu_0 H / k\subm{B}T)}{[1 + \exp(-\mu\subm{eff} \mu_0  H / k\subm{B}T)]^2},
\end{align*}
plus a constant to the $H\parallel c$ data above 0.45~T.
Here, $k\subm{B}$ is the Boltzmann constant. 
We used $N$ and $\mu\subm{eff}$ as fitting parameters, where $N$ would be $N\subm{A}$ and $\mu\subm{eff}$ would be $(1/2)g\mu\subm{B}$ for an ideal case with $N\subm{A}$ being the Avogadro constant, $g\simeq 2$ the $g$ factor for an electron, and $\mu\subm{B}$ the Bohr magneton. 
The result of this fitting is shown by the broken curve in Fig.~\ref{fig:c-H}(a). 

Then, this $f\subm{Sch}$ is subtracted from the data, as shown in Fig.~\ref{fig:c-H}(b), with an assumption that Schottky contribution should be field-direction independent. 
The normal-state data for $H\parallel c$ become flat, implying successful Schottky-contribution subtraction.
Nevertheless, we cannot deny possibilities that the low-field hump and plateau for in-plane field directions are due to additional Schottky-like contribution. 
On the other hand, this hump-plateau structure may reflect the multi-band nature of this superconductivity.
Therefore, it is difficult to perform an unambiguous separation between extrinsic SC contribution and  possible additional Schottky contribution.

Therefore, we performed various fitting analyses based on different models, as exemplified in Figs.~\ref{fig:c-H}(c) and (d).
As the model 1, we assume that additional Schottky contribution is absent. 
Therefore, we fit the low-field data below 0.2~T using the formula
\begin{align}
\frac{C(H)}{T} - f\subm{Sch}(H) = a_0 + a_{1/2}\sqrt{H} + a_1 H \label{eq:model1}
\end{align}
Results of the fitting are shown by the broken curves in Fig.~\ref{fig:c-H}(c) and the obtained $\sqrt{H}$ terms are shown by the purple curves. 
Clearly, the $\sqrt{H}$ terms are dominant at low fields. 
We have performed fittings by changing the fitting range, but the dominance of the $\sqrt{H}$ terms are concluded irrespective of the fitting range.

As the model 2, we assume that the data contains field-direction dependent additional Schottky contribution.
Here, we fit the low-field $a$ and $c$-axes data separately below 0.4~T using the formula
\begin{align}
\frac{C(H)}{T}  - f\subm{Sch}(H)= a_0 + a_{1/2}\sqrt{H} + a_1 H + f^\prime\subm{Sch}(H)\label{eq:model2}.
\end{align}
Notice that the parameters in the additional Schottky contribution $f^\prime\subm{Sch}$ is independent of those obtained in the first step.
We emphasize that $f^\prime\subm{Sch} \propto H^2$ for small $H$, thereby mathematically distinguishable from the $\sqrt{H}$ behavior.
Results of the fitting are shown by the broken curves in Fig.~\ref{fig:c-H}(d) and the obtained $\sqrt{H}$ terms are shown by the purple curves. 
One can notice that, even with inclusion of the additional Schottky term,  the $\sqrt{H}$ terms are still dominant at low fields. 
We have also performed fittings by changing the fitting range, but the $\sqrt{H}$ terms are found to be dominant irrespective of the fitting range.

From these analysis, we conclude that $\sqrt{H}$ contribution is dominant, irrespective of the choice of fitting assumption and of fitting ranges, although unambiguous separation of the Schottky contribution is difficult. 
This analysis provide additional support for the existence of a line-node-like gap structure in \csvs.

\section*{Examination of possible specific-heat oscillation from in-plane $\Hcc$ anisotropy}

We here comment on the specific-heat oscillation originating from $\Hcc$ anisotropy.
We here put two assumptions:
Firstly, a small in-plane $\Hcc$ six-fold anisotropy of the form 
\[
\Hcc(\phi) = H_0 + H_6\cos(6\phi)\,\,\, (H_6 \ll H_0)
\]
 exists.
Secondly, $\Ce/T$ obeys a universal form  $\Ce/T = g(h)$ as a function of the normalized field $h(\phi)=H/\Hcc(\phi)$.
Then, $\Ce/T$ at $H$ should be written as  
\[
\frac{\Ce(\phi)}{T} = g\left(\frac{H}{H_0}\right) - \left(\frac{\mathrm{d}g}{\mathrm{d}h}\right) \left(\frac{HH_6}{H_0^2}\right) \cos(6\phi)
\]
This is simply obtained by Tayler expansions
\[
\frac{H}{\Hcc(\phi)} = \frac{H}{H_0 + H_6\cos(6\phi)} \simeq \frac{H}{H_0}\left(1 - \frac{H_6\cos(6\phi)}{H_0}\right)
\]
 and 
\begin{align*}
g\left(\frac{H}{\Hcc(\phi)}\right) \simeq g\left[\frac{H}{H_0}\left(1 - \frac{H_6\cos(6\phi)}{H_0}\right)\right] 
\simeq g\left(\frac{H}{H_0}\right) - \left(\frac{\mathrm{d}g}{\mathrm{d}h}\right) \left(\frac{HH_6}{H_0^2}\right) \cos(6\phi).
\end{align*}
The second term of this equation indicate that the in-plane $\Hcc$ anisotropy would produce six-fold specific-heat oscillation with the amplitude 
\[
A_{6, \Hcc} = \left(\frac{\mathrm{d}g}{\mathrm{d}h}\right) \left(\frac{HH_6}{H_0^2}\right)
\]
 within the SC state.

\begin{figure}[t]
\begin{center}
\includegraphics[width=0.45\linewidth]{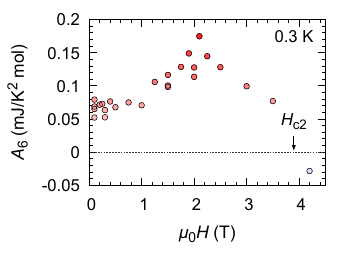}
\end{center}
\caption{
Field dependence of the six-fold specific heat oscillation amplitude $A_6$ at 0.3~K.
\label{fig:A6-H}
}
\end{figure}

The field-strength dependence of the specific heat (Fig.~\ref{fig:c-H}) is roughly linear in $H$ in the field range between 0.5 and 4.0~T, irrespective of the possible Schottky-like anomaly.
Thus, ${\mathrm{d}g}/{\mathrm{d}h}$ should be a nearly constant in this field range.
Then, $A_{6, \Hcc}$ should be linear in $H$. 
In contrast, as plotted in Fig.~\ref{fig:A6-H}, $A_6$ as a function of magnetic field exhibit non-monotonic field dependence with a broad peak at around 2~T.
This non-monotonic dependence is qualitatively different from the expectation $A_{6,\Hcc}\propto H$ mentioned above. 
Thus, we can safely conclude that the six-fold oscillation in the specific heat is not related to the $\Hcc$ anisotropy. 

%
%
%
%
%

\end{document}